\documentclass[a4paper,11pt]{article}
\pdfoutput=1
\usepackage{subcaption}
\usepackage{amsmath}
\usepackage[utf8]{inputenc}
\usepackage[T1]{fontenc}
\usepackage{algorithm,algorithmic}

\usepackage{jheppub}
\usepackage{xcolor}
\usepackage{enumerate}
\usepackage[section]{placeins}
\usepackage{booktabs}

\usepackage{tikz}
\usetikzlibrary{arrows.meta,backgrounds,positioning,calc}

\newcommand{\Q}{\mathbb{Q}}
\newcommand{\Fp}{\mathbb{F}_p}
\newcommand{\NF}{\operatorname{NF}}
\newcommand{\LM}{\operatorname{LM}}
\newcommand{\code}[1]{\texttt{#1}}

\definecolor{topcol}{RGB}{214,230,248}
\definecolor{midcol}{RGB}{252,226,196}
\definecolor{botcol}{RGB}{212,239,208}
\makeatletter
\renewcommand\@fpheader{}
\renewcommand\@journal{}
\makeatother
\title{\boldmath Efficient multivariate partial fractioning for scattering amplitudes}

\preprint{}
\author[a,b]{Bakul Agarwal,}
\author[c]{Andreas von Manteuffel,}
\author[b,d]{Anton Olsson}
\affiliation[a]{Higgs Centre for Theoretical Physics, School of Physics and Astronomy, The University of Edinburgh, Edinburgh EH9 3FD, United Kingdom}
\affiliation[b]{Institut f\"ur Theoretische Physik, Campus S\"ud, Karlsruher Institut f\"ur Technologie (KIT), D-76128, Karlsruhe}
\affiliation[c]{Institut f\"ur Theoretische Physik, Universit\"at Regensburg, 93040 Regensburg, Germany}
\affiliation[d]{Institute for Particle Physics Phenomenology, Durham University, Durham DH1 3LE, UK}
\emailAdd{bagarwal@ed.ac.uk}
\emailAdd{manteuffel@ur.de}
\emailAdd{anton.olsson@durham.ac.uk}

\preprint{{\small IPPP/26/98, KA-TP-41-2026, P3H-26-105}}

\abstract{
Multivariate partial fractioning has been observed to substantially simplify rational functions appearing in multi-loop scattering amplitudes.
The computation of the partial-fraction-decomposed form from a common-denominator representation can require significant computational effort.
We present two algorithms for efficiently performing the partial-fraction decomposition through polynomial reduction with respect to a Gr\"obner basis.
The first represents the reduction as a directed acyclic graph, sharing intermediate monomials between different reduction paths. 
Traversing this graph propagates numerator coefficients to the partial-fractioned form. 
The second algorithm uses a monomial-ordered max-heap to generate the graph
implicitly, accumulating all contributions to each monomial before
processing it. 
Combined with the iterated decomposition of the \textsc{MultivariateApart} approach, intermediate
cancellations are maximally exploited to yield a highly efficient
reduction routine. 
We demonstrate the performance of our algorithms 
on several complicated rational functions appearing in 
scattering amplitude computations. 
}

\begin{document}
\maketitle
\flushbottom
\section{Introduction}
\label{sec:intro}

Precision predictions for collider phenomenology often require the computation of multi-loop scattering amplitudes with many scales. 
Using integration-by-parts (IBP) reduction, these amplitudes can be mapped to linear combinations of scalar master integrals, with coefficients that are rational functions of the kinematic invariants and the space-time dimension. 
Symbolic computation of these rational functions suffers from severe intermediate expression swell; the conventional approach is to avoid this by reconstructing the rational functions using numerical evaluations over finite fields~\cite{vonManteuffel:2014ixa,Peraro:2016wsq}.
Traditionally, the rational functions are reconstructed in the so-called common-denominator form.
However, it is well known that these coefficients simplify drastically after multivariate partial fractioning~\cite{Abreu:2018zmy, Abreu:2019odu, Boehm:2020ijp, Heller:2021qkz};
it has therefore become an indispensable part of the standard multi-loop amplitude toolkit to apply some form of partial fractioning to the rational functions reconstructed in the common-denominator form.
In addition to the resulting expressions being much more compact, they are also better suited for numerical evaluation due to the removal of spurious overlapping singularities.

There are many publicly available implementations for this purpose~\cite{Feng:2012iq,Boehm:2020ijp,Bendle:2021ueg,Heller:2021qkz,Chestnov:2025svg,Chargeishvili:2024nut,Fekeshazy:2025mlh,Fekeshazy:2026nbn}.
These have been used in a number of recent state-of-the-art calculations to simplify the rational functions appearing therein.
However, the partial-fractioning procedure can be quite expensive computationally.
Here, we consider the Gr\"obner-basis method employed in Refs.~\cite{Pak:2011xt,Abreu:2019odu,Heller:2021qkz}; see
also \cite{DeLaurentis:2020qle,DeLaurentis:2022otd,Chawdhry:2023yyx,deKorte:2026zrl} for alternative approaches to partial fractioning.
In this approach, new variables are introduced for the inverse denominator factors, which turns the rational function into a polynomial. 
The partial-fraction decomposition is then obtained by polynomial reduction with respect to a Gr\"obner basis encoding the meaning of the inverse-denominator symbols.
In this paper, we build on the \textsc{MultivariateApart} method~\cite{Heller:2021qkz} and present refined algorithms for the partial-fractioning step itself, which substantially speed up the decomposition.
The first explicitly constructs a directed acyclic graph and obtains the partial-fractioned form by propagating the common-denominator coefficients through a graph traversal.
The second constructs the graph only implicitly and propagates the coefficients in decreasing monomial order using a max-heap, drawing on heap-based techniques for polynomial arithmetic~\cite{Johnson:1974,Monagan:2011}.

This article is structured as follows. In Section~\ref{sec:background}, we review multivariate partial fractioning based on Gr\"obner bases.
In Section~\ref{sec:graph}, we introduce partial-fraction graphs and show how traversal algorithms can be used both to generate linear relations between the coefficients in partial-fractioned and common-denominator form as well as to partial fraction a specific rational function.
Section~\ref{sec:propagation} describes a variant based on a max-heap.
In Section~\ref{sec:examples}, we present benchmarks for applications in scattering-amplitude calculations and compare the different methods.
Finally, we summarise our results in Section~\ref{sec:summary}.

\section{Background}
\label{sec:background}

Consider a rational function $r(\vec{x})$ depending on a vector of variables $\vec{x}$,
\begin{align}
\label{eq:commonden}
  r(\vec{x}) \;=\; \frac{N(\vec{x})}{D(\vec{x})} \;=\; \frac{\sum_{i=1}^{n_c} c_i\, m_i(\vec{x})}{\prod_{j=1}^{n_d} (d_j(\vec{x}))^{\nu_j}}\,,
\end{align}
where the denominator $D(\vec{x})$ can be factorised in terms of the irreducible denominator factors $d_j(\vec{x})$ with exponents $\nu_j \in \mathbb{Z}^{+}$ and the numerator can be expanded as a sum of monomials $m_i(\vec{x})$ with coefficients $c_i \in \mathbb{Q}$.
In scattering amplitude calculations, the denominators of the rational functions typically factorise into polynomials of low degree, and in practice the relevant factors $d_j(\vec{x})$ can usually be anticipated in advance.
The exponents $\nu_j$ of the denominator factors can then be determined either by reconstructing $r(\vec{x})$ on univariate slices over finite fields~\cite{Abreu:2018zmy,Abreu:2019odu}, or from its values at rational points $\vec{x}$~\cite{Heller:2021qkz}.
For brevity, we drop the explicit $\vec{x}$ dependence and use the abbreviations
\begin{align*}
m_i = m_i(\vec{x})\,\,, \qquad d_j = d_j(\vec{x}) \,\, ,
\end{align*}
for the rest of this article.
Following Ref.~\cite{Heller:2021qkz}, we introduce $\vec{q}$ as explicit variables for inverse denominators, defined via $q_j = d_j^{-1}$, such that the rational function $r(\vec{x})$ can be written as a polynomial
\begin{align}
  \label{eq:rq}
  r(\vec{x}) \;=\; \Bigl(\sum_{i=1}^{n_c} c_i\, m_i\Bigr)\prod_{j=1}^{n_d} q_j^{\nu_j}\, ,
\end{align}
where the $w_i$ are monomials in the components of $\vec{x}$ and $\vec{q}$.
Consider the ideal
\begin{equation}
  I \;=\; \bigl\langle\, d_1q_1-1,\;\dots,\;d_{n_d}q_{n_d}-1 \,\bigr\rangle
  \;\subset\; \Q[\vec{q},\vec{x}]\, \, ,
  \label{eq:ideal}
\end{equation}
with $\Q[\vec{q},\vec{x}]$ being the ring of polynomials in the components of $\vec{q}$ and $\vec{x}$ over the rational numbers.
Every generator of $I$ vanishes when $q_j\to d_j^{-1}$. 
Hence the polynomial $\sum_i c_i\, m_i \prod_j q_j^{\nu_j}$ may be replaced by any other representative of its class modulo $I$.

Given a monomial order $\prec$ on $\Q[\vec{q},\vec{x}]$, let $G$ be a Gr\"obner basis~\cite{Buchberger:1965} of $I$.
A generator $g\in G$ with leading coefficient normalised to 1 is a $\Q$-linear combination
of $n_g$ monomials $u$, $v_j$,
\begin{equation}
    g = u^{(g)} - \sum_{j=1}^{n_g-1} \alpha_{j}^{(g)} v_j^{(g)}\,,\quad u=\LM(g)\,,\quad v_j^{(g)}\prec u^{(g)}\,,\quad \alpha_j^{(g)}\in\Q\,,
\end{equation}
where $\LM(g)$ denotes the leading monomial of $g$, i.e.\ its largest monomial with respect to $\prec$. 
Each such generator defines a replacement rule
\begin{equation}
  u^{(g)} \;\longmapsto\; \sum_{j=1}^{n_g-1} \alpha_{j}^{(g)}\, v_{j}^{(g)}\,,
  \label{eq:rule}
\end{equation}
expressing the leading monomial $u^{(g)}$ through strictly smaller monomials modulo $I$.
Similarly, reducing a monomial $w$ with $u^{(g)}\mid w$ replaces it according to
\begin{equation}
  w \;\longmapsto\; \sum_{j=1}^{n_g-1}\alpha_{j}^{(g)}\,v_{j}^{(g)}\,w/u^{(g)},  
\label{eq:rulew}
\end{equation}
and since the order is compatible with multiplication, all new monomials are strictly smaller than $w$. 
Applying the rules repeatedly until no leading monomial divides any remaining monomial yields the normal form with respect to $G$. 
It is unique and gives the partial-fractioned form
\begin{equation}
  r(\vec{x}) \;=\; \sum_{j=1}^{n_p} b_j\, a_j(\vec{x})\, Q_j(\vec{q}) \,\, ,
  \label{eq:pf}
\end{equation}
with $b_j \in \Q$ and monomials
\begin{align} 
  a_j(\vec{x}) \;=\; \prod_k x_k^{\eta_{j,k}}\,,
  \qquad Q_j(\vec{q}) \;=\; \prod_k q_k^{\mu_{j,k}}\,,
  \qquad
\end{align}
abbreviated by $a_j(\vec{x}) = a_j$, $Q_j(\vec{q}) = Q_j$.
The monomials $w_j$ in the partial-fractioned form above are irreducible, i.e.\ not divisible by any $u^{(g)}$. 
Optionally, the monomial ordering can be chosen such that the denominator factors in every term in Eq.~\eqref{eq:pf} are algebraically independent~\cite{Heller:2021qkz}.

Following Eqs.~\eqref{eq:rq} and~\eqref{eq:pf}, the partial-fraction decomposition of each term can be written as
\begin{align*}
    m_i \prod_{j=1}^{n_d} q_j^{\nu_j} \;=\; \sum_j \tilde{A}_{ij} \, a_j(\vec{x})\, Q_j(\vec{q}) \,.
\end{align*}
The coefficients in the two representations are related via
\begin{align}
  b_j \;=\; \sum_i \tilde{A}_{ij}\, c_i \,.
  \label{eq:relation}
\end{align}
In the following, we will present our approach to finding the \emph{decomposition matrix} $\tilde{A}$.

\section{Partial-fraction graphs}
\label{sec:graph}
In this section we introduce partial-fraction graphs and describe how they can be used to generate linear relations between coefficients in the common-denominator and partial-fractioned forms.

\subsection{Graph generation}
\label{sec:generation}

\begin{figure}[t]
\centering
\begin{tikzpicture}[
  >={Stealth[length=1.8mm]},
  n/.style={draw,rounded corners,minimum height=6mm,minimum width=10mm,inner sep=2pt,font=\small},
  top/.style={n,fill=topcol},
  mid/.style={n,fill=midcol},
  bot/.style={n,fill=botcol},
  dots/.style={font=\small}]
\node[top] (w1) at (0,0)   {$w_1$};
\node[top] (w2) at (2.4,0) {$w_2$};
\node[dots]     at (4.8,0) {$\cdots$};
\node[top] (wn) at (7.2,0) {$w_{n_c}$};
\node[mid] (u1) at (-0.6,-1.4) {$w_{n+1}$};
\node[mid] (u2) at (1.2,-1.4)  {$w_{n+2}$};
\node[mid] (u3) at (3.0,-1.4)  {$w_{n+3}$};
\node[dots]     at (4.8,-1.4)  {$\cdots$};
\node[mid] (uR1) at (6.6,-1.4) {$w_{k-1}$};
\node[mid] (uR) at (8.8,-1.4)  {$w_{k}$};
\foreach \xx in {-0.6,1.2,3.0,6.6,8.8} \node[dots] at (\xx,-2.4) {$\vdots$};
\node[mid] (k1) at (-0.6,-3.4) {$w_{l+1}$};
\node[mid] (k2) at (1.2,-3.4)  {$w_{l+2}$};
\node[mid] (k3) at (3.0,-3.4)  {$w_{l+3}$};
\node[dots]     at (4.8,-3.4)  {$\cdots$};
\node[mid] (kS1) at (6.6,-3.4) {$w_{m-1}$};
\node[mid] (kS) at (8.8,-3.4)  {$w_{m}$};
\node[bot] (b1) at (-0.6,-4.8) {$w_{m+1}$};
\node[bot] (b2) at (1.2,-4.8)  {$w_{m+2}$};
\node[bot] (b3) at (3.0,-4.8)  {$w_{m+3}$};
\node[dots]     at (4.8,-4.8)  {$\cdots$};
\node[bot] (bN1) at (6.6,-4.8) {$w_{m+n_{p-1}}$};
\node[bot] (bN) at (8.8,-4.8)  {$w_{m+n_p}$};
\foreach \s/\t in {w1/u1,w1/u2,w2/u2,w2/u3,wn/uR1,wn/uR,w2/uR1}
  \draw[->,black!60] (\s) -- (\t);
\foreach \s/\t in {k1/b1,k1/b2,k2/b2,k3/b3,k3/b2,kS1/bN1,kS/bN,kS/bN1}
  \draw[->,black!60] (\s) -- (\t);
\node[font=\footnotesize,anchor=west] at (9.7,0)    {input ($c_i$)};
\node[font=\footnotesize,anchor=west] at (9.7,-2.4) {intermediate};
\node[font=\footnotesize,anchor=west] at (9.7,-4.8) {irreducible ($b_j$)};
\end{tikzpicture}
\caption{Schematic partial-fraction graph.
Each node represents a monomial $w_i$, and each edge represents a term in a reduction rule~\eqref{eq:rulew}, labelled with the coefficient $\alpha_j^{(g)}$. Root nodes $R$ (blue) correspond to the monomials of the common-denominator form~\eqref{eq:rq}, with coefficients $c_i$. Leaf nodes $L$ (green) correspond to the irreducible monomials of the fully partial-fractioned form~\eqref{eq:pf}, with coefficients $b_i$. Intermediate nodes (orange) appear at intermediate stages of the reduction.
}
\label{fig:graph}
\end{figure}
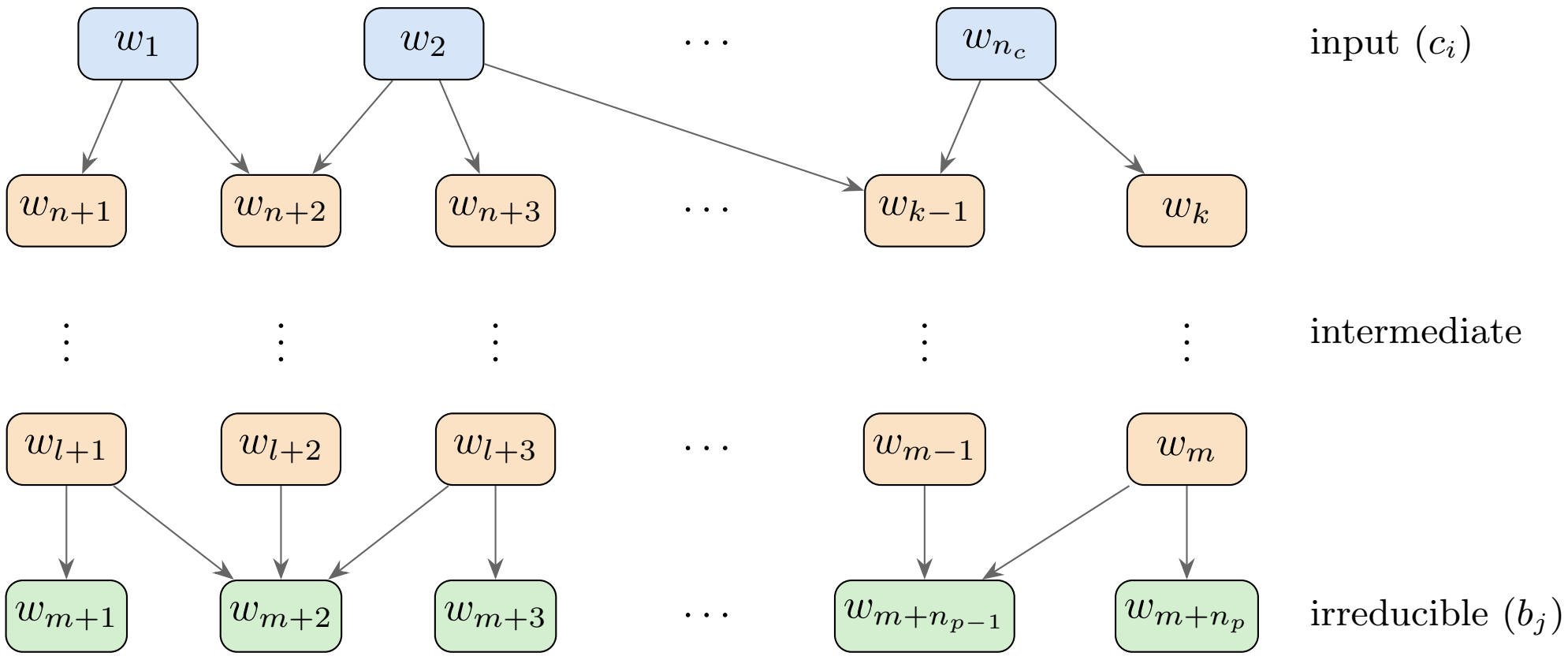
Consider a replacement rule~\eqref{eq:rulew} for a generator $g$ of the Gr\"obner basis $G$ applied to a monomial $w_i$.
In graph language, this rule connects a parent node $w_i$ divisible by $\LM(g)$ to a set of child nodes $v_j^{(g)}w_i/\LM(g)$ through edges with weights $\alpha_j^{(g)}$.
For a given rational function $r(\vec{x})$ in the common-denominator form, written in terms of the inverse denominators (see Eq.~\eqref{eq:rq}) and with \emph{arbitrary} coefficients $c_i$, a partial-fraction graph $\Gamma$ is constructed as follows:
\begin{enumerate}
    \item Let $R = \{w_i = m_i\prod_j^{n_d}q_j^{\nu_j}\}$ be the set of root nodes, representing the monomials in the common-denominator representation~\eqref{eq:commonden} of a rational function $r(\vec{x})$.
    \item For the first generator $g$ such that $\mathrm{LM}(g) \, | \, w_i$, a replacement rule $\tilde{g}$ generates $n_g-1$ edges $w_i \xrightarrow{\;\alpha_{j}^{(g)}\;} \, v_{j}^{(g)}\, w_i /u^{(g)}$ between $w_i$ and the child nodes $w_j=v_{j}^{(g)}\, w_i /u^{(g)}$.
    \item This process is repeated for each new node $w_i$ and terminates at nodes that are irreducible with respect to $G$. These nodes correspond to the monomials in the partial-fraction decomposition~\eqref{eq:pf}. They form the leaves of $\Gamma$, and we denote their set by $L = \{w_j =  a_j Q_j \}$.
\end{enumerate}
The resulting graph is illustrated in Figure~\ref{fig:graph}.
Since every edge points to nodes corresponding to strictly smaller monomials, the resulting structure is a finite directed acyclic graph.
Note that, by construction, identical monomials are represented using a single node, so reductions shared by different top-layer nodes are recorded only once. 

In practice, the graph $\Gamma$ is represented by a list of edges $\{(s,t,\alpha)\}$, where $s$ is a parent node (source), $t$ is a child node (target), and $\alpha$ is the edge weight. 
The $\{(s,t,\alpha)\}$ are the non-zero entries in the corresponding weighted adjacency matrix $A$. 
For a directed acyclic graph $\Gamma$, the matrix $A^n$ encodes the edge weights of all paths of length $n$~\cite{Jiang2012}.
The weighted sum of all paths is then given by
\begin{align}
    A_S = \sum_{k=0}^{\infty} A^k.
\end{align}
Note that the adjacency matrix $A$ is nilpotent i.e. $A^{K+1} = 0$ where $K$ is the length of the longest path between any two nodes in the graph.
The sum can thus be truncated,
\begin{align}
\label{eq:A_S}
    A_S = \sum_{k=0}^{K} A^k \, .
\end{align}
The matrix $A_S$ contains the weighted sum of all paths between any two nodes in the graph.
The decomposition matrix $\tilde{A}$, containing the sum of edge weights along all paths connecting $W_i$ to $L_j$, is simply a block of the matrix $A_S$, where rows and columns of intermediate layers have been dropped.

\subsection{Graph traversal}
\label{sec:traversal}
The partial-fraction coefficients are determined by the decomposition matrix, which in principle can be computed using 
Eq.~\eqref{eq:A_S}.
This, however, requires a large number of matrix multiplications and can be computationally quite expensive.
Our method is to find the entries of $\tilde{A}$ directly via a graph traversal, which we have observed to be much more efficient on our examples.

First, we employ the graph to produce relations between unspecified coefficients in the common-denominator and in the partial-fractioned form. 
To achieve this, the traversal can be carried out either top-down (topological order) or bottom-up (reverse topological order).
Both directions take the same input, the set $R$ of root nodes and the set $L$ of leaf nodes, and produce the same output: 
the decomposition matrix $\tilde{A}$ in Eq.~\eqref{eq:relation}.
Both strategies follow the same procedure, described in Algorithm~\ref{alg:traverse},
and differ only in the orientation and order of the edges, and in the roles of $R$ and $L$:
\begin{itemize}
\item \textbf{Top-down.} The edges $w\xrightarrow{\alpha}w'$ are in
  their natural orientation, and $\Gamma$ is sorted by \emph{decreasing}
  monomial order of the source $w$. 
  The sources are the root nodes $X=R$, and the targets are the leaf nodes $Y=L$. 
  The entry $k$ of
  $\sigma(a_iQ_i)$ is the amount of $c_k$ that reaches $a_iQ_i$ i.e.
  $\bigl[\sigma(a_iQ_i)\bigr]_k=A_{ik}$.
\item \textbf{Bottom-up.} The edges are reverse oriented, $w'\xrightarrow{\alpha}w$, and $\Gamma$ is
  sorted by \emph{increasing} monomial order of the source
  $w'$. The sources are the leaf nodes, $X=L$, and the targets are the root nodes, $Y=R$. The entry $i$ of $\sigma(w_k)$ is the amount by which
  $w_k$ contributes to $b_i$, so $\bigl[\sigma(w_k)\bigr]_i=A_{ik}$.
\end{itemize}
Sorting by the monomial order of the source guarantees that every edge of the graph points to a strictly smaller monomial and that all contributions to a node have been accumulated before its own outgoing edges in $\Gamma$ are processed.
This implies that in either case, each edge of the graph is visited exactly once. 
The most efficient strategy depends on the size of the sets $R$ and $L$. 
During traversal, a vector of length $|X|$ is propagated along the edges. 
A good heuristic is therefore to choose the source nodes to be the smaller of $R$ and $L$. 

\begin{algorithm}[t]
\caption{Traversal of a partial-fraction graph.}
\label{alg:traverse}
\begin{algorithmic}[1]
\REQUIRE A graph $\Gamma = \{(s,t,\alpha)\}$ in processing order, source nodes $X$, target nodes $Y$
\ENSURE vectors $\sigma(y)$, indexed by $X$, for all $y\in Y$
\STATE $\sigma(w)\leftarrow 0$ for all nodes $w$
\STATE $\sigma(x)\leftarrow \mathbf{1}_x$ for all $x\in X$
\FORALL{$(s,t,\alpha)\in \Gamma$ in order}
  \IF{$\sigma(s)\neq0$}
    \STATE $\sigma(t)\leftarrow\sigma(t)+\alpha\,\sigma(s)$
  \ENDIF
\ENDFOR
\RETURN $\sigma(y)$ for all $y\in Y$
\end{algorithmic}
\end{algorithm}

The graph traversals described above can also be used to explicitly propagate specified coefficients $c_i\in\Q$, and thereby determine the partial-fractioned form for a specific rational function.
The graph is generated as usual for general coefficients $c_i$.
Assuming that the number of elements in $R$ is smaller than the number of elements of $L$, we choose the top-down direction.
We perform the top-down traversal with a minor modification to Algorithm~\ref{alg:traverse}:
we drop the indexing with respect to $X$ and directly initialise
\begin{equation}
\label{eq:explicitc}
  \sigma(x)\leftarrow c_x \qquad \forall\, x \in X,
\end{equation}
in step 2, where $c_x$ is the coefficient of the monomial $x$.
The output $\sigma(Y)$ gives then the $b_i$.

The $c_i$, $b_j$ and edge weights $\alpha$ are rational numbers.
In practice, one can perform the traversal over one or several prime fields followed by rational reconstruction. 
Since the graph was generated for generic $c_i$, it can be reused for multiple traversals with different coefficients coming from different prime fields.

\section{Monomial-ordered heaps}
\label{sec:propagation}
The graph-based approach described in Section~\ref{sec:graph} comes with the drawback that cancellations characteristic of scattering amplitudes manifest only during traversal, i.e. for explicit values of $c_i$ (see Eq.~\eqref{eq:explicitc}).
This cancellation can, in principle, be achieved without generating the full graph by instead propagating the coefficients during generation.
Simultaneous generation and propagation require reducing the monomials in the correct order fixed by the Gr\"obner basis. 
It is therefore necessary to continuously track which pending monomial is the most complicated with respect to the ordering. 
An efficient implementation for this purpose is using a \emph{max-heap}, sorted with respect to the monomial ordering~\cite{Johnson:1974,Monagan:2011}.

\begin{algorithm}[t]
\caption{Coefficient propagation via a monomial-ordered max-heap.}
\label{alg:heap}
\begin{algorithmic}[1]
\REQUIRE sum $\sum\nolimits_i c_i\,m_i \prod\nolimits_j q_j^{\nu_j}$ with $c_i\in\Q$,\;\;
rules $u^{(g)}\mapsto\sum_j \alpha_{j}^{(g)}v_{j}^{(g)}$ with $v_{j}^{(g)}\prec u^{(g)}$
\ENSURE the partial-fractioned form $\sum\nolimits_j b_j\,a_j\,Q_j$
\STATE $H\leftarrow$ max-heap of monomials; $C\leftarrow$ hash map monomial $\mapsto$ coefficient
\STATE \textsc{Add}\,\,$(m_i \prod\nolimits_j q_j^{\nu_j},c_i)$ for all $i$
\WHILE{$H\neq\emptyset$}
  \STATE $w \leftarrow$ pop the maximal monomial from $H$; $c\leftarrow C[w]$; remove $w$ from $C$
  \IF{$c=0$}
    \STATE \textbf{continue}
  \ENDIF
  \IF{some $u^{(g)}$ divides $w$ (first such $g$)}
    \STATE \textsc{Add}$(w\,v_{j}^{(g)}/u^{(g)},\;c\,\alpha_{j}^{(g)})$ for all $j$
  \ELSE
    \STATE emit $c\,w$ \COMMENT{irreducible: final term}
  \ENDIF
\ENDWHILE
\end{algorithmic}
\smallskip
\textsc{Add}$(v,a)$: \textbf{if} $v\in C$ \textbf{then} $C[v]\leftarrow C[v]+a$ \textbf{else} $C[v]\leftarrow a$ and push $v$ onto $H$.
\end{algorithm}

Our procedure for dynamic coefficient propagation is presented in Algorithm~\ref{alg:heap}.
The strategy is as follows: We initialise a max-heap $H$ with the numerator monomials $W_i$, which is sorted with respect to the monomial ordering $\prec$ and their coefficients are stored in a hash table $C$.
A monomial is processed by \textit{popping} from $H$, which picks out the most difficult remaining monomial, and applies the replacement rules to it. 
If it is irreducible, it is added to the result together with its coefficient, which is removed from $C$. 
If it is reducible, it spawns children which are \textit{pushed} to $H$ if they are not already in $C$. Existing children have their coefficients updated in $C$. 

In Algorithm~\ref{alg:heap}, the full denominator is multiplied onto the numerator before the reduction starts; each $W_i$ carries all inverse denominators at once. 
The rules then have to break these monomials down simultaneously in all $q_j$, and many of the intermediate monomials generated
along the way only cancel once contributions from different branches of the reduction meet. 
Following Ref.~\cite{Heller:2021qkz}, the denominator can instead be included one factor at a time; this is known as an \emph{iterated reduction}.
Setting $P_0=\NF\bigl(\sum_{i=1}^{n_c} c_i\,m_i\bigr)$ and $Q = \{q_1^{\nu_1}, \dots, q_{n_d}^{\nu_{n_d}} \}$, with $\NF$
the normal form of a polynomial found by applying Algorithm~\ref{alg:heap}, we build the partial-fractioned result iteratively
\begin{equation}
  P_j \;=\; \NF\bigl(q_j^{\nu_j}\,P_{j-1}\bigr)\,,\qquad j=1,\dots,n_d\,.
  \label{eq:iter}
\end{equation}
Given a Gr\"obner basis $G$, the partial-fractioned form obtained through polynomial reduction with respect to $ G$ is unique.
$P_{n_d}$ is thus the result obtained by directly applying Algorithm~\ref{alg:heap} to the original rational function with the full denominator.
Since $P_j$ only depends on the additional reduction due to the addition of $q_{j}$, the number of intermediate nodes can be much smaller due to cancellations occurring at each step.

As pointed out in Section~\ref{sec:traversal}, the coefficients are rational numbers in general.
To work exclusively with machine-sized integers, the $c_i$ and $\alpha_{j}^{(g)}$ are mapped to a finite field and the rational numbers $b_i$ are reconstructed at the end from one or more primes. 

\section{Examples}
\label{sec:examples}

The graph and heap algorithms are implemented in a private \textsc{C++} code.
In our applications, we employ the monomial ordering generated by the \textsc{MultivariateApart} package~\cite{Heller:2021qkz} and compute the Gr\"obner basis with \texttt{slimgb}~\cite{Brickenstein:2010} in \textsc{Singular}~\cite{Singular}.
For the heap algorithm, but not for the graph algorithm, we follow \textsc{MultivariateApart} and employ an iterated decomposition, successively including denominator factors to exploit cancellations early on.

We compare the performance of our algorithms against the \texttt{ApartReduce} function in the \textsc{MultivariateApart} package, using its \textsc{Mathematica} and \textsc{Form}-based reduction routines in the iterated approach.
%
%
%
We also compare against the \texttt{MultivariateApart\_kl} implementation in \textsc{Singular}, provided by the external \textsc{pfd-parallel} package~\cite{Bendle:2021ueg}. 
It picks its own ordering, which differs slightly from the original \textsc{MultivariateApart} ordering, leading to small differences in the result due to different tie-breaking. 
We find that this has negligible impact on runtime.
The code computes a Gr\"obner basis internally and performs an iterated decomposition.
With \texttt{MultivariateApart\_kl}, 
we find that in some cases the total runtime is significantly larger than the time spent on the iterated decomposition itself, due to additional computational steps such as output formatting and the Gr\"obner basis computation.
In an attempt to facilitate a comparison on a more equal footing, whenever it is relevant, we report the time spent in the iterated decomposition step, extracted from the program's logs.
We note in passing that, for our examples, a plain call to \textsc{Singular}'s \texttt{reduce} function without iterated decomposition is substantially slower than all of the other approaches discussed here.

The examples we discuss below are IBP coefficients taken from scattering amplitude computations. In the ancillary files, we provide \texttt{ancillary.m}, which contains \textsc{Mathematica} expressions of the rational functions (common-denominator form), monomial orderings, Gr\"obner bases and inverse-denominator abbreviations.
All reductions are run single-threaded on one core of an AMD EPYC 7763 CPU.

\subsection{Two-loop amplitudes for five-parton scattering}
The first example is the largest rational function appearing in the two-loop amplitude for five-point massless scattering \cite{Agarwal:2023suw}. The reconstructed common-denominator expression has $204\,525$ terms in the numerator, and with our Gr\"obner basis, the resulting partial-fractioned representation consists of $4\,453$ terms,
corresponding to a reduction from $\sim85$\,MB to $\sim2.7$\,MB. 

In Table~\ref{tab:massless2loop} the timings and memory requirements for partial fractioning this rational function are presented.
%
Due to the relatively large number of terms, the \texttt{ApartReduce} timings improve significantly when a \texttt{PartitionSize} is set, and even more with the \textsc{Form}-based evaluation. \texttt{MultivariateApart\_kl} is nevertheless about four times faster than \texttt{ApartReduce} with \textsc{Form}. 
The graph algorithm runs about twice as fast as \texttt{MultivariateApart\_kl}, but requires considerably more memory because the full graph has to be constructed for arbitrary numerator coefficients. 
The heap algorithm performs best: it is $67\times$ faster than \texttt{MultivariateApart\_kl} while using only slightly more memory.

To gauge how important the cancellations are for the performance of each method, we also partial fraction the same function but with each numerator coefficient shifted by a small rational number, $c_i\to c_i(1+k_i/1000)$ with $k_i\in\{\pm1,\dots,\pm5\}$. In this case, the delicate cancellations that we expect to see in IBP coefficients are destroyed. Indeed, we observe that instead of a simplification, the number of terms increases by almost a factor of four under partial fractioning. The timings for each method can be seen in Table~\ref{tab:massless2loop_generic}.
The \textsc{Mathematica} version of \texttt{ApartReduce} did not finish within 1 day and was aborted.
The heap, graph, \texttt{MultivariateApart\_kl} and \texttt{ApartReduce} with \textsc{Form} all require more time and memory than in the example before but still obtain a result.
For \texttt{MultivariateApart\_kl}, the iterated decomposition itself needs about 5 hours, and the total runtime is more than 20 hours, with most of the time spent on formatting the result. 
\texttt{ApartReduce} with \textsc{Form} also suffers a significant slowdown due to the increased complexity.
Although the heap also slows down by a factor of $10$, it is $524 \times$ ($2071 \times$ in total) faster than \texttt{MultivariateApart\_kl} in this case.
The graph is affected the least (relatively), since its generation step is independent of the values of the numerator coefficients. The heap remains the most performant out of our methods.

\begin{table}[t]
  \centering
  \small
  \setlength{\tabcolsep}{4pt}
  \begin{tabular}{lrrrrr}
  \toprule
   & Heap & Graph & \texttt{MultivariateApart\_kl} & \texttt{ApartReduce} & \texttt{ApartReduce}+\textsc{Form} \\
  \midrule   
  time (s)    & $3.8$ & $117$     & $254$ & $8\,767$ & $1\,072$ \\
  memory (MB) & $482$ & $16\,036$ & $175$ & $643$ & $922$ \\
  \bottomrule
  \end{tabular}
  \caption{Comparison of runtime and memory required to partial fraction the largest IBP coefficient
  in massless five-parton scattering at two loops.
  \texttt{ApartReduce} is run with the same Gr\"obner basis and
  ordering as the heap and graph methods, with the options \texttt{Iterate -> True} and
  \texttt{PartitionSize -> 1000}, or with \texttt{UseFormProgram -> True} (\textsc{Form}).}
  \label{tab:massless2loop}
  \end{table}

 \begin{table}[t]
  \centering
  \small
  \setlength{\tabcolsep}{4pt}
  \begin{tabular}{lrrrrr}
  \toprule
    & Heap & Graph & \texttt{MultivariateApart\_kl} & \texttt{ApartReduce} & \texttt{ApartReduce}+\textsc{Form} \\
  \midrule 
  time (s)    & $35$      & $202$     & $18\,356$ ($72\,502$) & $>1$ day & $24\,890$ \\
  memory (MB) & $2\,498$ & $17\,706$ & $1\,933$ & --- & $1\,843$ \\
  \bottomrule 
  \end{tabular}
  \caption{As Table~\ref{tab:massless2loop}, but with every numerator coefficient $c_i$ replaced by a
  nearby random rational value, $c_i\to c_i(1+k_i/1000)$ with $k_i\in\{\pm1,\dots,\pm5\}$.
  For \texttt{MultivariateApart\_kl}, the time of the iterated reduction is given; the total time
  in parentheses is due to slow result formatting. The \texttt{ApartReduce} run without \textsc{Form}
  had not finished after $1$ day and was aborted.}
  \label{tab:massless2loop_generic}
  \end{table}

\subsection{Two-loop amplitudes for $gg \to ZZ$ with top-quark loops}
The two-loop helicity amplitudes for the process $gg \to ZZ$ with full top-quark mass effects were computed in Ref.~\cite{Agarwal:2020dye}. The helicity amplitudes were expressed in terms of form factors, which were reduced to an independent set of master integrals multiplied by rational functions. After fixing the masses of the $Z$ boson and the top quark to numerical values, and taking a Laurent expansion in the dimensional regulator $\epsilon$, the resulting rational functions depend only on the Mandelstam variables $s$ and $t$. 

We select the ten largest rational coefficients in the form factors, measured by the number of terms in their numerators.
The difficulty here lies not so much in the number of terms, but in the more complicated denominator polynomials with higher degrees.
Table~\ref{tab:ggzz} gives the respective timings for their partial-fraction decomposition with our implementations, \texttt{MultivariateApart\_kl} and the \texttt{ApartReduce} variants.
The timings in the table are times for the actual decomposition step, which is an important distinction in this case.
\texttt{MultivariateApart\_kl} recomputes the Gr\"obner basis each time with \texttt{std}, 
which dominates the runtime. The time in parentheses is the out-of-the-box performance of \texttt{MultivariateApart\_kl}, while the time next to it is the time for the iterated decomposition implementation. 

\begin{table}[t]
          \centering
          \small
          \setlength{\tabcolsep}{4pt}
          \begin{tabular}{lrrrrrrr}
          \toprule
         \multicolumn{1}{l}{Form} &  \multicolumn{1}{c}{Terms} & \multicolumn{1}{c}{Terms} & & & \texttt{Multivariate}- & & \texttt{ApartReduce} \\
          \multicolumn{1}{l}{factor} & common den. & part.\ fract. & Heap & Graph & \texttt{Apart\_kl} & \texttt{ApartReduce} & +\textsc{Form} \\
          \midrule
          ggZZ1  & $4\,417$ & $1\,449$ & $0.6$ & $18$ & $5.7$ ($792$) & $224$ & $1\,109$ \\
          ggZZ2  & $4\,404$ & $1\,480$ & $0.7$ & $23$ & $5.8$ ($797$) & $206$ & $1\,119$ \\
          ggZZ3  & $4\,404$ & $1\,464$ & $0.7$ & $22$ & $5.7$ ($806$) & $205$ & $997$ \\
          ggZZ4  & $4\,388$ & $1\,300$ & $0.6$ & $16$ & $5.5$ ($802$) & $204$ & $1\,041$ \\
          ggZZ5  & $4\,385$ & $1\,377$ & $0.6$ & $17$ & $5.5$ ($802$) & $203$ & $1\,135$ \\
          ggZZ6  & $4\,381$ & $1\,348$ & $0.6$ & $18$ & $5.4$ ($825$) & $206$ & $947$ \\
          ggZZ7  & $4\,376$ & $1\,414$ & $0.6$ & $17$ & $5.9$ ($804$) & $203$ & $1\,164$ \\
          ggZZ8  & $4\,372$ & $1\,416$ & $0.7$ & $21$ & $5.5$ ($832$) & $220$ & $998$ \\
          ggZZ9  & $4\,372$ & $1\,320$ & $0.6$ & $21$ & $5.4$ ($822$) & $200$ & $917$ \\
          ggZZ10 & $4\,372$ & $1\,302$ & $0.6$ & $21$ & $5.3$ ($820$) & $200$ & $909$ \\
          \bottomrule
          \end{tabular}
          \caption{
          Timings (in seconds, on one CPU core) to partial fraction the ten largest coefficients in two-loop form factors for $gg\to ZZ$ with massive top quarks.
    The number of terms in the common-denominator numerator and in the partial-fractioned result is displayed for each form factor. For \texttt{MultivariateApart\_kl}, the first number excludes the time to compute the Gr\"obner basis with \code{std} ($\approx 800$\,s); the number in parentheses is the total runtime. \texttt{ApartReduce} is run with the same Gr\"obner basis and ordering as the heap and graph methods, with the option \texttt{Iterate -> True}, or with \texttt{UseFormProgram -> True}
  (\textsc{Form}).}
      \label{tab:ggzz}
      \end{table}

For the \texttt{ApartReduce} evaluation in Mathematica, specifying a \texttt{PartitionSize} slowed the computation down by about a factor of two, so we do not use this option here. The \textsc{Form}-based evaluation is about four times as slow as the Mathematica one, and both are considerably slower than the other methods.
The graph takes around 20 seconds,
\texttt{MultivariateApart\_kl} about $5-6$ seconds (but more than $13$ minutes of actual runtime)
and the heap is the fastest at about half a second for each rational function.

The full two-loop $gg \to ZZ$ form factors involved $24\,519$ unique rational functions. Partial fractioning these directly with \texttt{MultivariateApart\_kl} was not easily possible as it spends $\sim 13$ minutes on many of the functions for the Gr\"obner basis computations. With our heap implementation, we obtained partial-fractioned results for all form factors in a few hours (including all overhead) on one CPU.

\section{Summary}
\label{sec:summary}
Multivariate partial fractioning can be cast as polynomial reduction with respect to a Gr\"obner basis by mapping the inverse of each denominator factor to a new symbol, so that rational functions become polynomials.
Building on this idea, and in particular on the \textsc{MultivariateApart} method~\cite{Heller:2021qkz}, we presented in this work two algorithms that exploit the fact that every replacement of a monomial produces strictly smaller monomials, allowing contributions from different reduction paths to be combined before subsequent rules are applied.

The explicit graph formulation records each intermediate monomial once and represents the reduction through a directed acyclic graph.
The graph can be traversed to expose linear relations between common-denominator and partial-fractioned coefficients. 
This allows propagating explicit numerator coefficients through the graph to obtain the partial-fractioned form. 
It is limited by the fact that it must retain all intermediate monomials and edges, and that cancellations between numerator coefficients manifest only during traversal. 
This problem is resolved using the monomial-ordered heap, which facilitates dynamic graph generation and on-the-fly coefficient propagation in descending monomial order. 
Combining this strategy with iterated reductions, cancellations occurring at intermediate stages are maximally exploited to yield a highly efficient partial-fractioning algorithm.

We benchmarked our methods on several complicated rational functions that appear in scattering amplitudes. 
In these applications, the heap-based method performs best; compared with the other approaches we tested, it typically reduces runtimes significantly.
While the heap benefits significantly from the cancellations that typically occur in scattering-amplitude calculations, it also remains highly competitive for generic numerator structures as well.

\acknowledgments

We would like to thank Giuseppe De Laurentis and Claire de Korte for discussions on related topics.
This research has been supported by the Deutsche Forschungsgemeinschaft (DFG, German Research Foundation) under grant 396021762 - TRR 257, the STFC Consolidated Grant “Particle Physics at the Higgs Centre”, and the UK Science and Technology Facilities Council under contracts ST/X000745/1 and ST/X003167/1.
Claude Opus 5.5 (Anthropic) and Codex (OpenAI) were used for part of the code implementation and benchmarks.

\bibliographystyle{JHEP}
\bibliography{references}

\end{document}